\ifdefined\XeTeXrevision\else\ifdefined\luatexversion\else\pdfoutput=1\fi\fi
\documentclass[sigconf,natbib=true,nonacm]{acmart}

\usepackage{amsmath,amsfonts}
\usepackage{booktabs}
\usepackage{multirow}
\usepackage{graphicx}
\usepackage{xcolor}
\usepackage{subcaption}

\newcommand{\model}{\textsf{DualSpec}}
\newcommand{\modellight}{\textsf{DualSpec-Lite}}
\newcommand{\modelt}{\textsf{DualSpec-T}}
\newcommand{\parhead}[1]{\par\textit{#1}\hspace{0.4em}}
\renewcommand\footnotetextcopyrightpermission[1]{}
\setcopyright{none}

\begin{document}

\title{DualSpec: Joint Spectral Inversion and Distillation for LLM-enhanced Sequential Recommendation}

\author{Zesheng Li}
\affiliation{%
  \department{School of Computer Science and Technology}
  \institution{University of Chinese Academy of Sciences}
  \city{Beijing}
  \country{China}
}
\email{lizesheng26@mails.ucas.ac.cn}

\author{Yudian Wang}
\affiliation{%
  \department{School of Computer Science and Technology}
  \institution{University of Chinese Academy of Sciences}
  \city{Beijing}
  \country{China}
}
\email{wangyudian26@mails.ucas.ac.cn}

\author{Chengchang Pan}
\authornote{Corresponding authors.}
\affiliation{%
  \department{School of Computer Science and Technology}
  \institution{University of Chinese Academy of Sciences}
  \city{Beijing}
  \country{China}
}
\email{166353314@qq.com}

\author{Honggang Qi}
\authornotemark[1]
\affiliation{%
  \department{School of Computer Science and Technology}
  \institution{University of Chinese Academy of Sciences}
  \city{Beijing}
  \country{China}
}
\email{hgqi@ucas.ac.cn}

\renewcommand{\shortauthors}{Zesheng Li, Yudian Wang, Chengchang Pan, and Honggang Qi}

\begin{abstract}
A detail that varies little across product descriptions can determine what a user chooses next. Sequential recommenders that compress text embeddings before learning from behavior risk losing such details, especially for rare items with few interactions. We introduce \model{}, which learns directed item relations before compression. A linear teacher uses the same coefficients to predict the next item and reconstruct the original language embeddings. The teacher can rank items directly, but each past item contributes a fixed score at a given position. We distill these scores into a neural student that also learns from observed choices how the influence of an item varies with its context. We test which semantic directions matter by fixing the student's initialization and varying the features available to the teacher. Restricting the teacher to the leading 128 of 3,072 principal components reduces long-tail NDCG@10 by $11.3\%$ on Beauty and $5.4\%$ on Toys. On both datasets, the remaining components alone outperform the leading 128 on rare targets. Across three Amazon categories, combining student and teacher scores improves NDCG@10 by $71.6\%$ to $89.5\%$ over the strongest baseline in each category. The student alone (\modellight{}) retains $84\%$ to $91\%$ of these gains. On Yelp, adding teacher scores improves discovery of unseen items but lowers the ranks of repeat targets. This explains why the student achieves the highest NDCG while the combined model achieves the highest recall. Code is available at \url{https://github.com/LIZESHENG13/DualSpec}.

\end{abstract}


\maketitle
\pagestyle{plain}
\setlength{\parfillskip}{0pt plus .39\columnwidth}
% Keep prose spacing compact and let float gaps absorb small column differences.
\setlength{\parskip}{0pt plus .4pt}
\setlength{\textfloatsep}{8pt plus 2pt minus 2pt}
\setlength{\dbltextfloatsep}{8pt plus 2pt minus 2pt}
\setlength{\floatsep}{7pt plus 2pt minus 2pt}
\setlength{\dblfloatsep}{7pt plus 2pt minus 2pt}
\section{Introduction}
\label{sec:intro}

\begin{figure}[t]
    \centering
    \includegraphics[width=\columnwidth]{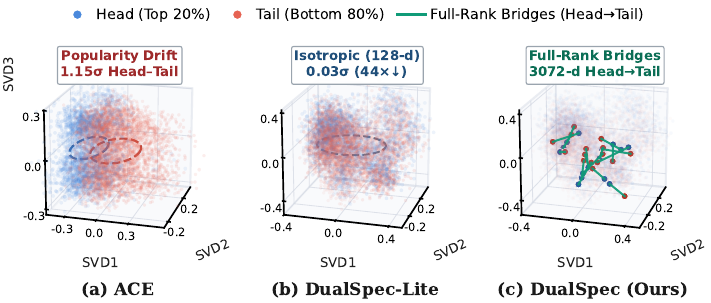}
    \caption{Trained head and tail item embeddings on Amazon Beauty: (a)~spectral compression (\textsc{ACE}~\cite{lee2026ace}), (b)~\modellight{}, and (c)~\model{} with sparse full-rank links.}
    \label{fig:motivation}
\end{figure}

Sequential recommenders predict the next item from patterns in users' interaction histories~\cite{hidasi2016gru4rec,kang2018sasrec,sun2019bert4rec}. For long-tail items, however, interaction logs often contain too few occurrences to establish when an item is relevant. A widely adopted remedy for sparse behavioral evidence is to encode item descriptions offline with a pretrained language model and feed the resulting embeddings into a compact sequence backbone~\cite{hou2022unisrec,liu2024llmesr}. In this way, even rarely purchased products benefit from rich textual semantics without incurring online language-model inference latency.

A central challenge is fitting high-dimensional language representations into the far smaller latent space of a sequential recommender. For example, an LLM may produce $3{,}072$-dimensional item embeddings, whereas a standard sequence backbone operates in a $128$-dimensional space. Prior methods whiten textual embeddings, reserve subspaces for collaborative signals, or rescale dominant semantic directions~\cite{zhang2024whitenrec,hu2025alphafuse,lee2026ace}. While effective at compressing text, these designs leave open \emph{when} user behavior should guide compression. Whenever a projection is derived from text alone, the model commits to which semantic distinctions survive before observing how users transition between items.

Consider a shopper seeking a spare battery after buying a camera. Across the catalog, purchase histories readily indicate that batteries often follow cameras. Among several nearly identical batteries, however, compatibility may hinge on a single model number. A model number may account for little variance across the catalog and still determine which battery fits. Once compression obscures it, the backbone must relearn the pairing from sparse purchases alone, which a rarely bought battery seldom supplies.

This tension persists during fine-tuning, where frequent items serve as prediction targets far more often than rare ones. As a descriptive check of how popularity shapes a compressed space after training, we inspect \textsc{ACE}~\cite{lee2026ace}, a representative spectral compression method that selects and rescales leading text directions before sequence training. On Amazon Beauty, the mean projections of popular and long-tail items along the leading singular direction differ by $1.15$ standard deviations (Figure~\ref{fig:motivation}(a)). This separation motivates examining both which items receive exposure and how accurately the model ranks rare targets.

\emph{Can a compact sequence model learn from distinctions in item descriptions that its initial text projection discards?}

We study this question with \model{}. A linear teacher learns directed item relations from complete text embeddings and observed transitions. It can rank candidates directly by adding the contributions of past items. This raises a second question. \emph{What can a neural student learn beyond the teacher's ranking?}

Consider two shoppers who have just viewed the same camera. One has been comparing accessories and the other has been browsing replacement cameras. The teacher gives the last camera the same contribution to a battery's score in both histories. Earlier items can change the total score, but they cannot change how the teacher interprets that last view.

We therefore train the student with two complementary signals. The teacher assigns probability to plausible alternatives, including rare products that seldom appear as labels. Observed choices let the student learn when the surrounding history changes the relevance of those alternatives. Distillation lets semantic information reach the student even when its initial projection omits it.

On Amazon Beauty, \modellight{} narrows the head--tail gap along the leading direction to $0.03$ standard deviations (Figure~\ref{fig:motivation}(b)). Tail NDCG@10 rises from $0.0177$ for \textsc{ACE} to $0.0513$, and tail exposure rises from $28.4\%$ to $45.6\%$. Adding teacher scores at inference raises tail NDCG@10 to $0.0562$ (Figure~\ref{fig:motivation}(c)).

\noindent\textit{Contributions.} We make three contributions to sequential recommendation with language embeddings.
\begin{itemize}
    \item We provide direct spectral-truncation evidence that low-variance semantic directions discarded by rank-128 SVD carry substantial long-tail predictive signal, and evaluate both accuracy and catalog exposure across popularity groups.
    \item We introduce \model{}, which solves for directed item relations jointly from full-rank text and sequential behavior, and \modellight{}, which transfers those rankings into a standalone compact backbone with zero teacher storage at inference.
    \item We evaluate both variants across three Amazon categories and Yelp. Separating repeat and discovery events reveals when consulting the teacher helps at inference.
\end{itemize}

\section{Related Work}
\label{sec:related}

\parhead{Text representations for sequential recommendation.}
Sequence backbones such as \textsc{GRU4Rec}, \textsc{Caser}, \textsc{SASRec}, and \textsc{BERT4Rec} learn item representations from interaction contexts~\cite{hidasi2016gru4rec,tang2018caser,kang2018sasrec,sun2019bert4rec}. Text supplies complementary evidence for sparse items: early modality-based approaches (\textsc{UniSRec}, \textsc{MoRec}, \textsc{RecFormer}) learn transferable text encoders~\cite{hou2022unisrec,yuan2023morec,li2023recformer}, while quantization and generative retrieval discretize text into semantic codes~\cite{hou2023vqrec,rajput2023tiger}. A lightweight alternative injects frozen LLM embeddings offline into standard sequence backbones~\cite{harte2023llm2x}, enhanced via dual-view modeling, contrastive alignment, or projectors~\cite{liu2024llmesr,liu2025llmemb,sheng2025alpharec}.

Because frozen LLM embeddings are highly anisotropic~\cite{ethayarajh2019contextual}, recent methods reshape their spectrum: \textsc{WhitenRec} applies ZCA whitening~\cite{zhang2024whitenrec}, \textsc{AlphaFuse} learns ID residuals in the semantic null space~\cite{hu2025alphafuse}, \textsc{ACE} applies anisotropy-controllable shrinkage~\cite{lee2026ace}, and follow-up works study intent regularization, multi-layer fusion, latent flows, and spectral decoupling~\cite{kim2026intreg,zheng2026imfuse,chen2026lsfsr,jin2026unispecrec}. Rather than relying solely on input-side compression or post-reduction adaptation, \model{} first solves for directed transitions in the full-rank semantic space and distills those rankings into a compact backbone; we also benchmark against pairwise recency rules and independent behavioral and semantic experts under the same split.

\parhead{Linear models of item relations.}
Sparse linear models such as \textsc{SLIM}~\cite{ning2011slim}, \textsc{EASE}~\cite{steck2019ease}, and \textsc{EDLAE}~\cite{steck2020edlae} estimate item relations via zero-diagonal self-reconstruction. Extensions integrate side information~\cite{ning2012cslim,jeunen2020closed} or session recency (\textsc{SLIST}~\cite{choi2021slist}), while \textsc{ELSA}~\cite{vancura2022elsa} and \textsc{SANSA}~\cite{spisak2023sansa} avoid dense $I{\times}I$ inversion. In \modelt{}, one shared precision inverse couples directed next-item prediction with full-rank LLM embedding reconstruction, scaled via matrix-free Woodbury-PCG streaming.

\parhead{Distillation between linear and neural recommenders.}
Knowledge distillation transfers ranking structure via soft teacher targets~\cite{hinton2015distilling,tang2018rd,kang2020derrd,chen2023unkd}. Whereas \textsc{LINK}~\cite{choi2025link} distills a neural recommender into a linear transition matrix, we study the reverse direction: distilling a full-rank linear teacher into a compact neural student, using $K$-fold cross-fitting to prevent target leakage and synthetic pairs to broaden catalog context coverage.

\section{Problem Formulation and Motivation}
\label{sec:prelim}

\subsection{Next-item prediction with text features}
Let $\mathcal I$ be a catalog of $I$ items. Given a user's chronologically ordered history $S=(i_1,\ldots,i_L)$, a sequential recommender ranks all candidates $j\in\mathcal I$ by their scores $s(S,j)$ to predict the next item $i_{L+1}$. A frozen language model encodes each item's description as a row of $\mathbf F_{\rm raw}\in\mathbb R^{I\times D}$, while the sequence backbone maintains a compact item table $\mathbf E\in\mathbb R^{I\times d}$ with $d\ll D$. Under tied input and output embeddings, a standard scoring rule is
\begin{equation}
 \mathbf u=f_\theta(\mathbf E_S),\qquad
 s(S,j)=\mathbf u^\top\mathbf E_{j:}^{\top},
\end{equation}
where $\mathbf E_S$ stacks the history rows in chronological order. Each item thus plays two roles: as a history entry it supplies context for subsequent choices, and as a candidate it competes as the next target.

\subsection{Which distinctions survive compression?}
A common strategy initializes $\mathbf E$ by projecting textual features onto a lower-dimensional subspace~\cite{hu2025alphafuse,lee2026ace}. Consider the spectral map in \textsc{ACE}~\cite{lee2026ace}: given an input matrix $\mathbf H=\mathbf U\Sigma\mathbf V^\top$ with singular values $\sigma_1\geq\sigma_2\geq\cdots$, its $k$-th output column is
\begin{equation}
 \label{eq:ace_svd}
 \Phi_d(\mathbf H)_{:k}=
 \underbrace{\mathbf U_{:k}\vphantom{\frac{\sigma_k}{\sqrt{\sigma_k^2+\lambda_{\rm svd}}}}}_{\text{item direction}}\;
 \underbrace{\frac{\sigma_k}{\sqrt{\sigma_k^2+\lambda_{\rm svd}}}}_{\text{spectral weight}},
 \qquad k\leq d.
\end{equation}
When $\mathbf H=\mathbf F_{\rm raw}$, catalog descriptions alone dictate both the retained directions and their spectral weights.

Consider two items whose descriptions differ only along discarded directions. Writing $\mathbf V_d$ for the leading $d$ right singular vectors, their feature difference satisfies
\begin{equation}
 (\mathbf H_{i:}-\mathbf H_{j:})\mathbf V_d=\mathbf 0.
\end{equation}
Since $\mathbf H\mathbf V_d=\mathbf U_{:,1:d}\Sigma_{1:d,1:d}$, the two items receive identical initial embeddings under Eq.~\eqref{eq:ace_svd}. They therefore start with identical scores for every history, even when users consistently select them after distinct products. Recovering such fine-grained contrasts requires accessing the full $D$-dimensional space together with behavioral order before reducing to $d$ dimensions.

\subsection{Learning from sparse transitions}
Fine-tuning can separate such items only when interaction histories provide sufficient evidence. Under full-catalog cross-entropy, the gradient for candidate $j$ given the observed target $y$ is
\begin{equation}
 \frac{\partial\ell}{\partial s(S,j)}
 =p(j\mid S)-\mathbf{1}\{j=y\},
\end{equation}
where $p$ denotes the softmax distribution over candidates. A rare item seldom receives the positive label needed to raise its score, and it appears in few prefixes, leaving limited evidence about what follows it. Both forms of sparsity require richer supervision than one-hot next-item labels alone.

We therefore estimate directed item relations in the full-rank textual space using observed sequential order, and transfer them into the compact backbone primarily through ranking distillation over observed and catalog-covering synthetic histories (complemented by warm-started item embeddings). Because the same item table also scores previously seen items, we model repeat consumption separately from cross-item transitions.

\section{Methodology}
\label{sec:method}

The central design choice in \model{} is to estimate item relations while full-rank textual features remain intact. Consider a popular camera alongside a compatible long-tail battery: we want behavioral evidence about what follows the camera to inform its representation, and we want the battery's description to guide scoring even when it seldom appears as a target. We therefore learn a directed weight $W_{ij}$ from historical item $i$ to candidate $j$, reusing that weight to measure how well $i$ reconstructs item $j$'s text.

\begin{figure*}[t]
    \centering
    \includegraphics[width=\textwidth]{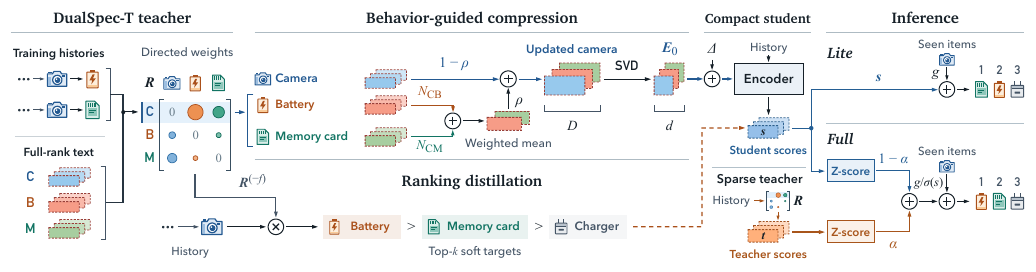}
    \caption{Overview of \model{}. Text and training histories jointly define a directed teacher whose neighborhoods guide compression and whose predictions supervise the student. \modellight{} serves the compact student alone, whereas \model{} also uses the teacher's sparse item neighborhoods to score candidates at inference.}
    \label{fig:framework}
\end{figure*}

Figure~\ref{fig:framework} shows how the teacher guides feature aggregation before projection and supervises the student's rankings during training. We use the same teacher to score observed histories and short synthetic histories that begin with infrequent items.

\subsection{Learning item relations before compression}
\label{sec:seq_scae}

\parhead{From histories to directed examples.}
For each user, we extract the longest available training prefix and its target, turning every transition along the sequence into one prefix--next-item pair. Let $\mathbf{e}^{(I)}_j$ denote the $j$-th catalog basis vector. For a history $S=(i_1,\ldots,i_L)$, we define the recency-weighted row vector
\begin{equation}
 \mathbf{h}_{\gamma}(S)=
 \sum_{\ell=1}^{L}\gamma^{L-\ell}(\mathbf{e}^{(I)}_{i_\ell})^\top.
\end{equation}
Each occurrence contributes additively, with unit weight on the most recent item. Stacking $\mathbf{h}_{\gamma_{\rm tr}}(S)$ and $(\mathbf{e}^{(I)}_j)^\top$ over all $M$ transitions yields sparse matrices $\mathbf{X},\mathbf{Y}\in\mathbb{R}^{M\times I}$.

\parhead{One set of coefficients for two tasks.}
We center each row of $\mathbf{F}_{\rm raw}$ by the catalog mean, normalize it to unit $\ell_2$ norm, and store the resulting vectors as columns of $\mathbf{F}\in\mathbb{R}^{D\times I}$. For candidate $j$, column $\mathbf{w}_j$ of $\mathbf{W}$ simultaneously predicts next-item occurrences via $\mathbf{X}\mathbf{w}_j$ and reconstructs textual features via $\mathbf{F}\mathbf{w}_j$. Our closed-form linear teacher (\modelt{}) solves both tasks jointly:
\begin{equation}
\label{eq:seq_scae_obj}
\begin{aligned}
 \min_{\operatorname{diag}(\mathbf W)=\mathbf 0}\;
 &\underbrace{\|\mathbf Y-\mathbf X\mathbf W\|_F^2}_{\text{next-item prediction}}\\
 &+\underbrace{\eta\|\mathbf F-\mathbf F\mathbf W\|_F^2}_{\text{text reconstruction}}
 +\underbrace{\lambda\|\mathbf W\|_F^2}_{\text{ridge penalty}}.
\end{aligned}
\end{equation}
The zero-diagonal constraint prevents an item from copying its own features and excludes direct self-transitions; we handle repeat consumption separately in Section~\ref{sec:dual}.

\parhead{Matching the scales of the two tasks.}
Each semantic column has unit squared norm, whereas history column norms scale with interaction density. We parameterize
\begin{equation}
\label{eq:autoscale}
 \bar d=\|\mathbf X\|_F^2/I,\qquad
 \eta=c_\eta\bar d,\qquad \lambda=c_\lambda\bar d.
\end{equation}
This parameterization is scale-invariant: replicating every transition $m$ times scales all three terms in Eq.~\eqref{eq:seq_scae_obj} by $m$, leaving the minimizer unchanged while $c_\eta$ and $c_\lambda$ govern relative semantic reconstruction and ridge regularization.

\parhead{Solution and interpretation.}
Write $\mathbf G=\mathbf F^\top\mathbf F$ and define
\begin{equation}
\begin{aligned}
 \mathbf A&=\mathbf X^\top\mathbf X+\eta\mathbf G+\lambda\mathbf I,\\
 \mathbf C&=\mathbf X^\top\mathbf Y+\eta\mathbf G.
\end{aligned}
\end{equation}
Because $(\mathbf X^\top\mathbf Y)_{ij}$ captures how strongly $i$ precedes $j$, $\mathbf C$ is asymmetric. Meanwhile, $\eta\mathbf G$ enters candidate evidence in $\mathbf C$ and predictor correlations in $\mathbf A$, shaping weights among co-occurring items.

\begin{proposition}
\label{prop:closed_form}
For $\lambda>0$, let $\mathbf P=\mathbf A^{-1}$ and $\mathbf W_0=\mathbf P\mathbf C$. The unique minimizer of Eq.~\eqref{eq:seq_scae_obj} has columns
\begin{equation}
\label{eq:seq_scae_sol}
 \mathbf w_j^*=
 \underbrace{(\mathbf W_0)_{:j}\vphantom{\frac{(\mathbf W_0)_{jj}}{P_{jj}}}}_{\text{unconstrained fit}}
 -\underbrace{\frac{(\mathbf W_0)_{jj}}{P_{jj}}\,\mathbf P_{:j}}_{\text{diagonal correction}}.
\end{equation}
\end{proposition}
\begin{proof}
The Hessian for each column is $2\mathbf A\succ0$. With multiplier $2\mu_j$ for $W_{jj}=0$, stationarity yields $\mathbf A\mathbf w_j=\mathbf C_{:j}-\mu_j\mathbf e^{(I)}_j$. Multiplying by $\mathbf P$ at coordinate $j$ gives $\mu_j=(\mathbf W_0)_{jj}/P_{jj}$ ($P_{jj}>0$). Strict convexity makes this solution unique.
\end{proof}

Two limiting cases clarify how the modalities interact. When $\mathbf Y=\mathbf X$ and $\eta=0$, Eq.~\eqref{eq:seq_scae_sol} reduces identically to \textsc{EASE}~\cite{steck2019ease}. When item $j$ never appears as a training target, $\mathbf C_{:j}=\eta\mathbf G_{:j}$, yet its description still induces incoming weights shaped by catalog-wide behavioral correlations captured in $\mathbf P$.

\parhead{Sparse neighborhoods.}
For each source $i$, we retain its $B$ largest positive outgoing weights (or all positive entries if fewer exist) and divide by the mean row maximum of $\mathbf W^*_+$, yielding sparse matrix $\mathbf R$ used for propagation, distillation, and optional fusion. Across all four benchmarks, dense semantic coupling ensures every item keeps $B=128$ strictly positive neighbors (zero empty rows) and every training history has $\ge 128$ positive teacher candidates, preventing zero-score tie-breaking in top-$k$ targets.

\subsection{Transferring relations to a compact model}
\label{sec:lite}

\parhead{Behavior-guided compression.}
While a column of $\mathbf W^*$ aggregates evidence for a target, compression reads $\mathbf R$ by \emph{row} to identify likely successors of each source. Let $\mathbf N$ keep the top $b_{\rm prop}$ neighbors per row of $\mathbf R$, row-normalized wherever nonempty. We propagate full-rank textual features from these successors into each source item:
\begin{equation}
\label{eq:scae_prop}
 \mathbf H=\underbrace{(1-\rho)\mathbf F_{\rm raw}}_{\text{source features}}
 +\underbrace{\rho\,\mathbf N\mathbf F_{\rm raw}}_{\text{successor features}},
 \qquad 0\leq\rho\leq1.
\end{equation}
A camera thus absorbs textual cues from compatible accessories even when the reverse transition is weak, with all $D$ dimensions still intact. Applying the spectral map in Eq.~\eqref{eq:ace_svd} to $\mathbf H$ and rescaling to a shared standard deviation yields $\mathbf E_0$, with $\rho=0$ recovering purely text-based spectral compression.

We freeze the resulting $d$-dimensional anchor $\mathbf E_0$ and learn a zero-initialized residual $\Delta$, setting $\mathbf E=\mathbf E_0+\Delta$. Given history $S$, the sequence backbone outputs $\mathbf u=f_\theta(\mathbf E_S)$ and scores candidate $j$ via $s_j(S)=a\cos(\mathbf u,\mathbf E_{j:})$ with a trainable positive scale $a$.

\parhead{Why distill a teacher that can rank directly?}
Given a sparse teacher $\mathbf R'$, let $\gamma=\gamma_{\rm ev}$ and $Z_L=\sum_{\ell=1}^L\gamma^{L-\ell}$. Its raw scores are
\begin{equation}
 \mathbf t(S,\mathbf R')=\mathbf h_{\gamma}(S)\mathbf R'/Z_L .
\end{equation}
Replace item $a$ at position $m$ with $b$, keeping all other positions fixed. The change in the raw score of candidate $j$ is
\begin{equation}
 \Delta t_j=\underbrace{\gamma^{L-m}/Z_L}_{\text{position weight}}
 \underbrace{(R'_{bj}-R'_{aj})}_{\text{item effect}} .
\end{equation}
For fixed $L$ and $m$, this difference is independent of the surrounding items. A nonlinear encoder can learn how the effect of the same substitution varies across histories. We train it to use the teacher's distribution over plausible successors while learning from observed targets when to deviate from that distribution.

\parhead{Ranking distillation.}
Let $z(\mathbf v)=(\mathbf v-\bar v)/\sigma(\mathbf v)$ standardize a vector across real items. Over the top-$k$ teacher items $\mathcal T_k$, we form soft targets $q=\operatorname{softmax}(z(\mathbf t)_{\mathcal T_k}/T)$ at temperature $T$, while the student produces full-catalog probabilities $p=\operatorname{softmax}(\mathbf s)$:
\begin{equation}
\label{eq:oof_kd}
 \ell_k(S,\mathbf R')=-\sum_{j\in\mathcal T_k}q_j\log p_j.
\end{equation}
Top-$k$ teacher targets focus supervision on plausible successors while the student normalizes them against the entire catalog.

\parhead{Out-of-fold targets for real histories.}
To prevent target leakage across a user's own transitions, we partition training users into $K$ folds and score each fold $f$ with a teacher $\mathbf R^{(-f)}$ fitted on the remaining $K-1$ folds. Both behavioral products $\mathbf X^\top\mathbf X$ and $\mathbf X^\top\mathbf Y$ are rescaled by $K/(K-1)$ to preserve the semantic-collaborative balance under the full-train values of $\eta$, $\lambda$, and the global weight scale. Averaging $\ell_{k_{\rm real}}(S,\mathbf R^{(-f)})$ over real histories yields $\mathcal L_{\rm real}$, while Eq.~\eqref{eq:scae_prop} uses all training users.

\parhead{Giving rare items a turn as context.}
Even when a teacher ranks rare targets accurately, infrequent items rarely appear as \emph{source} prefixes during training. We therefore synthesize short histories outside observed user sequences. Letting $n_i$ denote training occurrence counts, we draw a random fold $f$ per batch and sample pairs as
\begin{equation}
\label{eq:tail_chain}
\begin{aligned}
 \Pr(i)&\propto \max(n_i,1)^{-1/2},\\
 j\mid i,f&\sim\operatorname{Uniform}
 \big(\operatorname{Top}_{b_{\rm seed}}(\mathbf R^{(-f)}_{i:})\big).
\end{aligned}
\end{equation}
Catalog-level seeding expands context coverage across infrequent items far beyond empirical interaction frequencies (where head items dominate), while the second draw supplies a coherent successor; we also test an equal-budget uniform-seed variant in Section~\ref{sec:experiments}. Scoring $(i,j)$ combines rows $i$ and $j$ in the ratio $\gamma_{\rm ev}:1$, and averaging $\ell_{k_{\rm tail}}((i,j),\mathbf R^{(-f)})$ yields $\mathcal L_{\rm tail}$, directly supervising outgoing transitions across the full catalog.

\subsection{Training and inference}
\label{sec:dual}

\parhead{Learning when to recommend a seen item.}
Although a zero diagonal excludes direct self-transitions from the teacher, users legitimately revisit items in repeatable domains. We let observed next-item labels govern how history membership adjusts candidate scores. Letting $\mathbf m(S)_j$ indicate whether $j$ occurs in $S$, we define
\begin{equation}
\label{eq:hist_gate}
\begin{aligned}
 g(S)&=\beta+\mathbf w^\top\mathbf u,\\
 \mathbf s_{\rm lite}(S)&=\mathbf s(S)+g(S)\mathbf m(S).
\end{aligned}
\end{equation}
Initialized strictly at zero, this affine gate shifts all seen items uniformly, preserving relative orderings within seen and unseen sets. Observed labels train the gate, whereas both distillation losses operate on the unadjusted logits $\mathbf s(S)$ in Eq.~\eqref{eq:oof_kd}.

\parhead{Training objective.}
Letting $\mathcal L_{\rm next}$ denote the mean cross-entropy of $\mathbf s_{\rm lite}$ against observed next items, we minimize
\begin{equation}
\label{eq:total_loss}
\begin{aligned}
 \mathcal L={}&\underbrace{\mathcal L_{\rm next}}_{\text{observed labels}}
 +\underbrace{\lambda_{\rm real}\mathcal L_{\rm real}}_{\text{real histories}}\\
 &+\underbrace{\lambda_{\rm tail}\mathcal L_{\rm tail}\vphantom{\frac{\lambda_{\rm id}}{I+1}}}_{\text{synthetic histories}}
 +\underbrace{\frac{\lambda_{\rm id}}{I+1}\|\Delta\|_F^2}_{\text{residual penalty}}.
\end{aligned}
\end{equation}
The denominator accounts for the padding row, and all teacher tables remain frozen throughout training. For \textsc{BERT4Rec}, we retain its standard auxiliary masked-item objective alongside Eq.~\eqref{eq:total_loss}.

\parhead{Two deployment options.}
\modellight{} serves Eq.~\eqref{eq:hist_gate} directly: its anchor and residual fold into a single item table, incurring zero teacher storage at inference. Full \model{} additionally consults the full-train teacher $\mathbf R$, standardizing each branch per history for scale-matched fusion:
\begin{equation}
\label{eq:dual_fusion}
\begin{aligned}
 \mathbf s_{\rm dual}={}&
 \underbrace{(1-\alpha)z(\mathbf s)}_{\text{student scores}}
 \;+\;\underbrace{\alpha z\big(\mathbf t(S,\mathbf R)\big)}_{\text{teacher scores}}\\
 &+\underbrace{\frac{g(S)}{\sigma(\mathbf s)}\mathbf m(S)}_{\text{seen-item adjustment}}.
\end{aligned}
\end{equation}
The mixing weight $\alpha$ governs the teacher's contribution, while dividing $g(S)$ by $\sigma(\mathbf s)$ puts the history adjustment in standardized score units. At $\alpha=0$, $\mathbf s_{\rm dual}$ is a positive affine transform of $\mathbf s_{\rm lite}$ and induces the identical ranking. Gathering sparse teacher scores over a history of length $L$ requires $O(LB)$ operations, plus $O(I)$ for catalog-wide standardization and score fusion.

\subsection{Computing neighborhoods at scale}
\label{sec:woodbury}

Although the teacher retains only $B$ neighbors per item, directly solving Eq.~\eqref{eq:seq_scae_sol} allocates multiple dense $I\times I$ matrices. We use dense inversion for moderate catalogs; for larger catalogs, we exploit the fact that the diagonal correction for target $j$ depends solely on two columns, $\mathbf P_{:j}$ and $(\mathbf P\mathbf C)_{:j}$, allowing target blocks to be streamed and discarded after updating neighbor lists.

\parhead{Separating sparse histories and dense features.}
Write $\mathbf M=\mathbf X^\top\mathbf X+\lambda\mathbf I$ and $\mathbf U=\sqrt{\eta}\mathbf F^\top$, so that $\mathbf A=\mathbf M+\mathbf U\mathbf U^\top$. We precompute $\mathbf V=\mathbf M^{-1}\mathbf U$ and Cholesky-factor $\mathbf K=\mathbf I+\mathbf U^\top\mathbf V$. For any right-hand block $\mathbf Z$, the Woodbury identity yields
\begin{equation}
\label{eq:woodbury}
 \mathbf P\mathbf Z=\mathbf Q-\mathbf V\mathbf K^{-1}
 (\mathbf U^\top\mathbf Q),\qquad
 \mathbf Q=\mathbf M^{-1}\mathbf Z.
\end{equation}
Linear systems in $\mathbf M$ are solved matrix-free via batched Jacobi-preconditioned conjugate gradients using only $\mathbf X^\top(\mathbf X\mathbf Q)+\lambda\mathbf Q$, so we never materialize the history Gram matrix.

\parhead{Streaming the constrained solution.}
For each target block $J$, we form $\mathbf C_{:J}=\mathbf X^\top\mathbf Y_{:J}+\mathbf U\mathbf U_{J:}^\top$ and apply Eq.~\eqref{eq:woodbury} to $[\mathbf I_{:J},\mathbf C_{:J}]$ for Eq.~\eqref{eq:seq_scae_sol}. Positive entries merge into each row's top-$B$ buffer, ensuring exact top-$B$ retention for the solver's computed coefficients; Section~\ref{sec:experiments} audits neighbor overlap and downstream student accuracy under finite-iteration PCG and reduced factor width $r<D$. Working memory scales linearly as $O(\operatorname{nnz}(\mathbf X)+M+(I+M)b+I(r+B)+r^2)$, avoiding $O(I^2)$ storage while scanning all target blocks before pruning.

\section{Experiments}
\label{sec:experiments}

We first measure ranking accuracy and catalog exposure (\textbf{RQ1}). We then separate discovery from repeat consumption (\textbf{RQ2}) and test which information the teacher transfers to the student (\textbf{RQ3}). Finally, we vary the text encoder and sequence backbone (\textbf{RQ4}) and measure the cost of training and serving both variants (\textbf{RQ5}).

\begin{table*}[t]
\centering
\caption{Full-catalog \textsc{Raw} test results on four datasets (128-d \textsc{SASRec}, \texttt{text-embedding-3-large}, seed 212). \textbf{Bold}/\underline{underline} mark best/runner-up; $^*$ denotes $p<0.01$ over reproduced \textsc{ACE} (one-tailed paired $t$-test). Across three seeds (212, 42, 2024), \modellight{} and \model{} achieve std $\le 0.0007$ on R@10 and $\le 0.0005$ on N@10; on Yelp, \modellight{} beats \textsc{ACE} on all four metrics for each of the three independent training seeds ($0.0391\pm 0.0002$ vs.\ $0.0386\pm 0.0001$ N@10).}
\label{tab:main_results}
\small
\renewcommand{\arraystretch}{1.10}
\setlength{\tabcolsep}{0pt}
\begin{tabular*}{\textwidth}{@{\extracolsep{\fill}}l rrrr c rrrr c rrrr c rrrr@{}}
\toprule
\multirow{2}{*}{\textbf{Model}} & \multicolumn{4}{c}{\textbf{Beauty}} && \multicolumn{4}{c}{\textbf{Toys}} && \multicolumn{4}{c}{\textbf{Yelp}} && \multicolumn{4}{c}{\textbf{Sports}} \\
\cmidrule{2-5}\cmidrule{7-10}\cmidrule{12-15}\cmidrule{17-20}
 & R@10 & N@10 & R@20 & N@20 && R@10 & N@10 & R@20 & N@20 && R@10 & N@10 & R@20 & N@20 && R@10 & N@10 & R@20 & N@20 \\
\midrule
SASRec~\cite{kang2018sasrec} & 0.0498 & 0.0255 & 0.0705 & 0.0307 && 0.0465 & 0.0253 & 0.0596 & 0.0285 && 0.0368 & 0.0256 & 0.0489 & 0.0286 && 0.0238 & 0.0119 & 0.0334 & 0.0144 \\
\midrule
LLM2X~\cite{harte2023llm2x} & 0.0827 & 0.0403 & 0.1181 & 0.0492 && 0.0881 & 0.0437 & 0.1241 & 0.0527 && 0.0590 & 0.0356 & 0.0851 & 0.0422 && 0.0500 & 0.0241 & 0.0746 & 0.0303 \\
WhitenRec+~\cite{zhang2024whitenrec} & 0.0781 & 0.0388 & 0.1184 & 0.0489 && 0.0869 & 0.0423 & 0.1268 & 0.0524 && 0.0500 & 0.0260 & 0.0799 & 0.0335 && 0.0421 & 0.0214 & 0.0641 & 0.0269 \\
LLMEmb~\cite{liu2025llmemb} & 0.0782 & 0.0372 & 0.1144 & 0.0463 && 0.0846 & 0.0396 & 0.1218 & 0.0490 && 0.0539 & 0.0305 & 0.0810 & 0.0373 && 0.0446 & 0.0224 & 0.0683 & 0.0284 \\
AlphaRec~\cite{sheng2025alpharec} & 0.0773 & 0.0384 & 0.1167 & 0.0482 && 0.0873 & 0.0428 & 0.1292 & 0.0534 && 0.0535 & 0.0281 & 0.0832 & 0.0355 && 0.0484 & 0.0250 & 0.0739 & 0.0314 \\
AlphaFuse~\cite{hu2025alphafuse} & 0.0864 & 0.0422 & 0.1263 & 0.0523 && 0.0931 & 0.0442 & 0.1317 & 0.0540 && 0.0604 & 0.0359 & 0.0879 & 0.0428 && 0.0523 & 0.0240 & 0.0778 & 0.0305 \\
ACE~\cite{lee2026ace} & 0.0886 & 0.0433 & 0.1288 & 0.0534 && 0.0977 & 0.0468 & 0.1342 & 0.0560 && 0.0610 & \underline{0.0384} & 0.0892 & \underline{0.0455} && 0.0535 & 0.0244 & 0.0796 & 0.0310 \\
\midrule
\textbf{\modellight{}} & \underline{0.1188}\rlap{$^*$} & \underline{0.0716}\rlap{$^*$} & \underline{0.1598}\rlap{$^*$} & \underline{0.0819}\rlap{$^*$} && \underline{0.1349}\rlap{$^*$} & \underline{0.0840}\rlap{$^*$} & \underline{0.1761}\rlap{$^*$} & \underline{0.0944}\rlap{$^*$} && \underline{0.0692}\rlap{$^*$} & \textbf{0.0391} & \underline{0.0979}\rlap{$^*$} & \textbf{0.0463} && \underline{0.0715}\rlap{$^*$} & \underline{0.0422}\rlap{$^*$} & \underline{0.0981}\rlap{$^*$} & \underline{0.0489}\rlap{$^*$} \\
\textbf{\model{}} & \textbf{0.1260}\rlap{$^*$} & \textbf{0.0743}\rlap{$^*$} & \textbf{0.1689}\rlap{$^*$} & \textbf{0.0851}\rlap{$^*$} && \textbf{0.1435}\rlap{$^*$} & \textbf{0.0887}\rlap{$^*$} & \textbf{0.1888}\rlap{$^*$} & \textbf{0.1002}\rlap{$^*$} && \textbf{0.0705}\rlap{$^*$} & 0.0371 & \textbf{0.1007}\rlap{$^*$} & 0.0447 && \textbf{0.0778}\rlap{$^*$} & \textbf{0.0455}\rlap{$^*$} & \textbf{0.1056}\rlap{$^*$} & \textbf{0.0525}\rlap{$^*$} \\
\bottomrule
\end{tabular*}
\end{table*}

\subsection{Experimental Setup}
\label{sec:setup}

\parhead{Datasets and splits.}
On 5-core Beauty (22,363 users / 12,101 items), Toys (19,412 / 11,924), Sports (35,598 / 18,357), and Yelp (30,449 / 20,038), we follow prior work~\cite{lee2026ace,kim2026intreg} by chronologically sorting each user's sequence, holding out the last item for test and penultimate for validation, and training on earlier interactions. Amazon test targets are all unseen, whereas Yelp has $5.39\%$ repeat validation and $6.65\%$ repeat test targets.

\parhead{Baselines and features.}
All models in Table~\ref{tab:main_results} use a 128-d \textsc{SASRec} backbone~\cite{kang2018sasrec}. We compare ID-only \textsc{SASRec} and six LLM-enhanced baselines---\textsc{LLM2X}~\cite{harte2023llm2x}, \textsc{WhitenRec+}~\cite{zhang2024whitenrec}, \textsc{LLMEmb}~\cite{liu2025llmemb}, \textsc{AlphaRec}~\cite{sheng2025alpharec}, \textsc{AlphaFuse}~\cite{hu2025alphafuse}, and \textsc{ACE}~\cite{lee2026ace}---sharing 3,072-d \texttt{text-embedding-3-large} features, plus matched pairwise-recency and separate-expert controls in RQ3.

\parhead{Ranking protocol, head--tail partition, and exposure.}
Using RecBole~\cite{zhao2021recbole}, we score the full catalog and report Recall and NDCG at cutoffs 10 and 20. Following \textsc{ACE}~\cite{lee2026ace}, we partition items strictly by training interaction count: the top $20\%$ most frequent items form the \emph{head} set and the remaining $80\%$ form the \emph{tail} set. Beyond accuracy, we report Top-10 tail exposure (share of Top-10 slots assigned to tail items) and catalog coverage@10 (fraction of items recommended at least once). Primary evaluation (\textsc{Raw}) keeps seen items eligible; \textsc{NoHist} masks all items in the user's history before ranking.

\parhead{Model selection, training, and multi-seed protocol.}
We train neural models with Adam for up to 80 epochs (batch size 256) with early stopping (patience 10 on validation NDCG@10, evaluated every epoch). On Sports, we tune baseline learning rates over $\{10^{-4}, 5{\times}10^{-4}, 10^{-3}\}$ on validation, selecting $10^{-4}$ for \textsc{SASRec}, \textsc{AlphaRec}, \textsc{LLM2X}, and \textsc{ACE}, and $5{\times}10^{-4}$ for \textsc{WhitenRec+}, \textsc{LLMEmb}, and \textsc{AlphaFuse} (zero init). Both \model{} variants use learning rate $5{\times}10^{-4}$ across all datasets. Tables~\ref{tab:main_results} and~\ref{tab:ablation} report seed 212. For repeated runs we report the mean and standard deviation over seeds 212, 42, and 2024. Code: \url{https://github.com/LIZESHENG13/DualSpec}.

\parhead{Teacher, distillation, and inference.}
We set $(\gamma_{\rm tr},\gamma_{\rm ev})=(0.8,0.7)$, $(c_\eta,c_\lambda)=(0.25,20)$, $B=128$, $b_{\rm prop}=32$, $\rho=0.4$, $\lambda_{\rm svd}=50$, and anchor std $0.1$. Each training prefix has at least 128 candidates with positive teacher scores. We use $K=5$ folds, $T=1.8$, $(k_{\rm real},k_{\rm tail})=(96,64)$, up to 256 synthetic pairs per batch ($b_{\rm seed}=5$), and $(\lambda_{\rm real},\lambda_{\rm tail},\lambda_{\rm id})=(3,2,5{\times}10^{-4})$. The cosine scale starts at 12 in $[1,40]$; at inference, \model{} uses $\alpha=0.18$ on Amazon and validation-selected $\alpha=0.04$ on Yelp.

\begin{table}[!b]
\centering
\caption{Exposure and coverage at rank 10. Exposure counts slots assigned to tail items. Coverage counts distinct items across all recommendation lists. Both are percentages.}
\label{tab:exposure}
\small
\begin{tabular*}{\linewidth}{@{\extracolsep{\fill}}lrrrr@{}}
\toprule
& \multicolumn{2}{c}{Tail exposure} & \multicolumn{2}{c}{Coverage}\\
\cmidrule(lr){2-3}\cmidrule(lr){4-5}
Dataset & ACE & \model{} & ACE & \model{}\\
\midrule
Beauty & 28.4 & 48.7 & 89.8 & 93.6\\
Toys & 30.2 & 52.3 & 88.6 & 91.8\\
Sports & 25.4 & 44.9 & 88.8 & 91.8\\
Yelp & 18.6 & 36.0 & 80.4 & 87.9\\
\bottomrule
\end{tabular*}
\end{table}
\subsection{Overall Performance and Exposure (RQ1)}
Table~\ref{tab:main_results} shows that \model{} achieves the highest Recall at both cutoffs across all four datasets and the highest NDCG on all three Amazon categories. Relative to the strongest baseline per metric on Amazon, Recall@10 rises by $42.2\%$--$46.9\%$ and NDCG@10 by $71.6\%$--$89.5\%$. Across three independent training seeds, variance is minimal ($\text{std}\le 0.0005$ on NDCG@10): \model{} averages $0.0744\pm 0.0002$ (Beauty), $0.0893\pm 0.0005$ (Toys), and $0.0456\pm 0.0001$ (Sports), versus \textsc{ACE} at $0.0410\pm 0.0005$, $0.0452\pm 0.0000$, and $0.0245\pm 0.0001$.

\parhead{Student performance.}
On Beauty, Toys, and Sports, \modellight{} reaches NDCG@10 of $0.0716$, $0.0840$, and $0.0422$. These scores retain $84\%$--$91\%$ of the full model's absolute gain over the strongest baseline in each category. On Toys, mean tail NDCG@10 across seeds rises from $0.0270\pm0.0002$ for \textsc{ACE} to $0.0690\pm0.0002$ for the student and $0.0753\pm0.0009$ for the combined model. On Sports, the combined model raises tail NDCG@10 from $0.0093$ to $0.0300$.

\parhead{Catalog exposure.}
Higher tail exposure can arise from repeatedly recommending the same small set of rare items. Table~\ref{tab:exposure} therefore reports how much of the catalog appears in at least one top-ten list. Both measures increase on all four datasets. Toys shows the largest shift in exposure, with tail items occupying just over half the slots. Yelp shows the largest increase in coverage, from $80.4\%$ to $87.9\%$.

\parhead{Trade-off on Yelp.}
On Yelp, \modellight{} leads NDCG@10 across all seeds ($0.0391\pm0.0002$ versus $0.0386\pm0.0001$ for \textsc{ACE}). Adding teacher scores raises mean Recall@10 to $0.0702$ and Recall@20 to $0.1012$ but reduces mean NDCG@10 by $0.0022$. The combined model thus retrieves more targets in the top ten, but the extra hits do not offset the loss in rank accuracy. To see which visits account for this difference, we next split the test cases according to whether the user has previously visited the target business.
\begin{table*}[!t]
\centering
\caption{Knowledge transfer, component ablations, and teacher spectral/expert controls on Beauty and Toys (\textsc{Raw} test set, seed 212). Direct fusion blends \modelt{} and \textsc{ACE} using a validation-selected weight; lower-panel teacher controls fix the student anchor by projecting the original text embeddings without neighborhood propagation ($\rho=0$).}
\label{tab:ablation}
\footnotesize
\renewcommand{\arraystretch}{1.05}
\setlength{\tabcolsep}{0pt}
\begin{tabular*}{\textwidth}{@{\extracolsep{\fill}}ll rrrr c rrrr@{}}
\toprule
\multirow{2}{*}{\textbf{Variant}} & \multirow{2}{*}{\textbf{Training or inference}} & \multicolumn{4}{c}{\textbf{Beauty}} && \multicolumn{4}{c}{\textbf{Toys}} \\
\cmidrule{3-6}\cmidrule{8-11}
 &  & R@10 & N@10 & R@20 & N@20 && R@10 & N@10 & R@20 & N@20 \\
\midrule
\textsc{SASRec}~\cite{kang2018sasrec} & ID-only neural backbone & 0.0498 & 0.0255 & 0.0705 & 0.0307 && 0.0465 & 0.0253 & 0.0596 & 0.0285 \\
\textsc{ACE} (ablation run) & Text-only spectral compression & 0.0860 & 0.0404 & 0.1260 & 0.0505 && 0.0962 & 0.0452 & 0.1376 & 0.0557 \\
\modelt{} & Linear teacher alone & 0.1189 & 0.0682 & 0.1606 & 0.0788 && 0.1351 & 0.0818 & 0.1753 & 0.0920 \\
\midrule
\modellight{} & Guided initialization only & 0.1008 & 0.0584 & 0.1404 & 0.0684 && 0.1103 & 0.0650 & 0.1488 & 0.0747 \\
\modellight{} & Distillation with text init.\ ($\rho=0$) & 0.1178 & 0.0714 & 0.1586 & 0.0816 && 0.1340 & \underline{0.0843} & 0.1739 & 0.0943 \\
\textbf{\modellight{}} & Guided init.\ and distillation & 0.1188 & \underline{0.0716} & 0.1598 & \underline{0.0819} && 0.1349 & 0.0840 & \underline{0.1761} & \underline{0.0944} \\
\midrule
\modelt{} + \textsc{ACE} & Direct fusion & \underline{0.1207} & 0.0688 & \underline{0.1608} & 0.0789 && \underline{0.1354} & 0.0821 & 0.1760 & 0.0924 \\
\textbf{\model{}} & Distilled student + sparse teacher & \textbf{0.1260} & \textbf{0.0743} & \textbf{0.1689} & \textbf{0.0851} && \textbf{0.1435} & \textbf{0.0887} & \textbf{0.1888} & \textbf{0.1002} \\
\midrule
\multicolumn{11}{@{}l}{\emph{Component ablations and teacher controls on \model{}}} \\
\addlinespace[2pt]
w/o semantic term & Behavioral teacher only ($c_\eta=0$) & 0.1006 & 0.0585 & 0.1402 & 0.0685 && 0.1198 & 0.0735 & 0.1601 & 0.0836 \\
w/o history gate & No seen-item adjustment ($g=0$) & 0.1172 & 0.0682 & 0.1620 & 0.0795 && 0.1346 & 0.0820 & 0.1809 & 0.0937 \\
w/o synthetic pairs & No synthetic chains ($\lambda_{\rm tail}=0$) & 0.1253 & 0.0730 & 0.1684 & 0.0839 && 0.1409 & 0.0864 & 0.1840 & 0.0973 \\
Uniform synthetic seeds & Equal-budget uniform item seeds & 0.1261 & 0.0744 & 0.1687 & 0.0851 && 0.1440 & 0.0892 & 0.1879 & 0.1004 \\
w/o OOF cross-fitting & In-sample teacher targets & 0.1273 & 0.0748 & 0.1690 & 0.0854 && 0.1422 & 0.0888 & 0.1858 & 0.0999 \\
\cmidrule(l){1-11}
Top-128 teacher ($\rho=0$) & Truncated leading 128 PCs only & 0.1224 & 0.0712 & 0.1641 & 0.0817 && 0.1418 & 0.0868 & 0.1848 & 0.0977 \\
Residual teacher ($\rho=0$) & Discarded tail PCs 129--3072 only & 0.1268 & 0.0748 & 0.1700 & 0.0857 && 0.1392 & 0.0853 & 0.1815 & 0.0960 \\
Separate experts ($\rho=0$) & Indep.\ beh.\ + sem.\ ridges ($\beta=0.6$) & 0.1262 & 0.0747 & 0.1678 & 0.0852 && 0.1407 & 0.0874 & 0.1846 & 0.0985 \\
Full-3072 teacher ($\rho=0$) & Joint full-rank teacher, fixed anchor & 0.1265 & 0.0745 & 0.1695 & 0.0854 && 0.1439 & 0.0887 & 0.1877 & 0.0998 \\
\bottomrule
\end{tabular*}
\end{table*}

\subsection{Masking, Calibration, and Domain Controls (RQ2)}
\begin{figure}[!b]
    \centering
    \includegraphics[width=\linewidth]{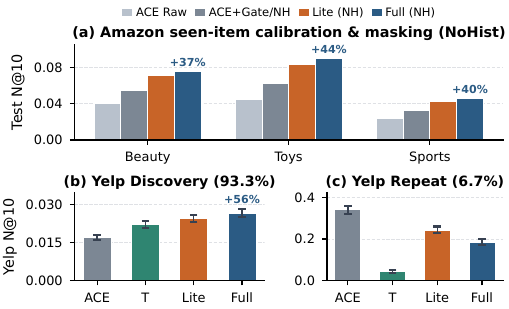}
    \caption{Amazon NDCG@10 with seen-item calibration and masking (a). Yelp NDCG@10 with 95\% confidence intervals for discovery (b) and repeat visits (c).}
    \label{fig:protocols}
\end{figure}

\parhead{Ranking unseen items on Amazon.}
All Amazon test targets are new to the user. We first tune a score adjustment for previously seen items on the validation set (\textsc{ACE+Gate}). This raises \textsc{ACE} NDCG@10 from $0.0404$ to $0.0553$ on Beauty, $0.0452$ to $0.0627$ on Toys, and $0.0244$ to $0.0327$ on Sports (Figure~\ref{fig:protocols}(a)). We then exclude seen items altogether. Under \textsc{NoHist}, \modellight{} scores $0.0716$, $0.0840$, and $0.0422$, while \model{} reaches $0.0757$, $0.0900$, and $0.0457$. Both variants retain an advantage when the ranking contains only unseen candidates.

\parhead{Discovery and repeat visits on Yelp.}
Figure~\ref{fig:protocols}(b)--(c) separates 28,424 discovery events from 2,025 repeat events. For discovery, NDCG@10 rises from $0.0171$ for \textsc{ACE} to $0.0222$ for the linear teacher (\modelt{}), $0.0245$ for the student, and $0.0266$ for the combined model. The ordering changes for repeat visits. Adding teacher scores lowers the student's NDCG@10 from $0.2438$ to $0.1851$. Although repeats account for just $6.65\%$ of test cases, the loss per repeat is about 28 times the gain per discovery. Weighting the two changes by their event frequencies gives
\begin{equation*}
 \underbrace{0.9335(0.0021)}_{\text{discovery gain}}
 -\underbrace{0.0665(0.0587)}_{\text{repeat loss}}
 \simeq -0.0019 .
\end{equation*}
The smaller repeat group therefore determines which model leads on aggregate NDCG@10. The same calculation also explains why masking all seen items would change the question on Yelp. It would exclude 2,025 correct targets from the candidate sets.

\parhead{Training prefixes.}
When all backbones train on the same 106,592 prefixes on Toys, NDCG@10 reaches $0.0538$ for \textsc{ACE}, $0.0846$ for \modellight{}, and $0.0905$ for \model{}. The student retains a $57.2\%$ advantage with matched training examples.

\subsection{What Drives the Student's Gains? (RQ3)}

\begin{figure*}[!t]
    \centering
    \includegraphics[width=\textwidth]{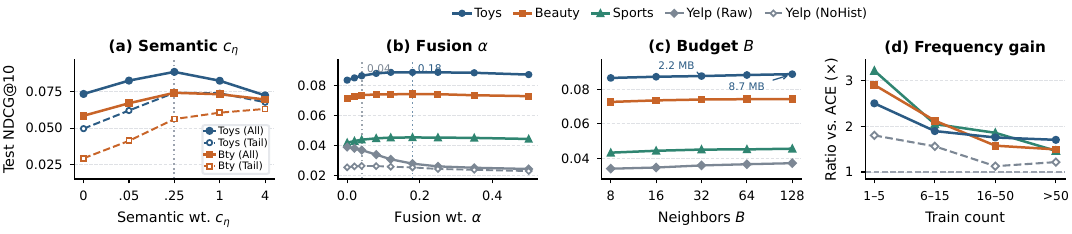}
    \caption{Sensitivity and frequency analysis of \model{}. (a) Semantic weight $c_\eta$ on Toys and Beauty (overall and tail NDCG@10). (b) Inference fusion weight $\alpha$. (c) Serving neighbor budget $B$ with Toys storage footprint. (d) NDCG@10 ratio over reproduced \textsc{ACE} by target training count (\textsc{NoHist} on Yelp).}
    \label{fig:analysis}
\end{figure*}
\begin{figure}[!b]
    \centering
    \includegraphics[width=\linewidth]{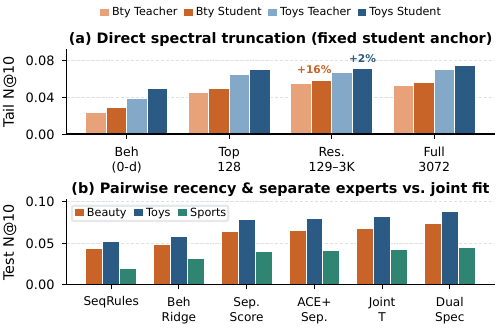}
    \caption{Mechanism controls. (a) Tail NDCG@10 when truncating the teacher's semantic spectrum while holding the student anchor fixed ($\rho=0$). (b) Pairwise recency (\textsc{SeqRules}) and independent behavioral/semantic experts versus joint \modelt{} and \model{}.}
    \label{fig:spectral_experts}
\end{figure}
\parhead{Initialization or distillation?}
Table~\ref{tab:ablation} reports separate ablation runs. We compare student variants within this table. Removing distillation lowers NDCG@10 from $0.0716$ to $0.0584$ on Beauty and from $0.0840$ to $0.0650$ on Toys. With distillation active, replacing guided initialization with a text-only projection changes NDCG@10 by at most $0.0003$. The larger effect comes from the teacher's predictions.

\parhead{Information beyond the leading directions.}
We fix the student's text projection ($\rho=0$), histories, and distillation procedure, and vary the semantic features available to the teacher. Restricting the teacher to the leading 128 principal components lowers tail NDCG@10 from $0.0566$ to $0.0502$ on Beauty and from $0.0743$ to $0.0703$ on Toys (Figure~\ref{fig:spectral_experts}(a)). Using only components 129--3072 yields $0.0584$ and $0.0718$, respectively. These discarded directions outperform the leading directions on rare targets in both categories. On Beauty they also exceed the full spectrum, whereas Toys benefits from combining both sets of directions.

\parhead{Joint fitting or separate experts?}
Figure~\ref{fig:spectral_experts}(b) compares linear predictors on identical splits. On Toys, recency-weighted co-occurrence scores $0.0520$ NDCG@10 and behavioral ridge regression scores $0.0587$. Combining independently fitted behavioral and semantic scores raises this to $0.0792$. The joint teacher reaches $0.0818$ and also leads the separate score blend on Beauty ($0.0682$ versus $0.0645$) and Sports ($0.0427$ versus $0.0400$).

We also blend the two experts' coefficient matrices before distillation, selecting $\beta=0.6$ on validation. With the same student initialization, separate and joint fitting give nearly identical NDCG@10 on Beauty ($0.0747$ and $0.0745$). Joint fitting leads on Toys ($0.0887$ versus $0.0874$) and uses a single inverse to estimate both semantic and behavioral relations.

\parhead{Training with the teacher versus combining scores.}
Directly combining \modelt{} and \textsc{ACE} with a validation-selected weight yields NDCG@10 of $0.0688$ on Beauty and $0.0821$ on Toys. The student alone exceeds both scores ($0.0716$ and $0.0840$). Combining that student with the same teacher raises NDCG@10 further to $0.0743$ on Beauty and $0.0887$ on Toys.

\parhead{Semantic reconstruction and history adjustment.}
Removing semantic reconstruction produces the largest drop among the component ablations in Table~\ref{tab:ablation}. Overall NDCG@10 falls by $21.3\%$ on Beauty and $17.1\%$ on Toys. Tail NDCG@10 falls by $48.0\%$ and $33.2\%$, respectively. Removing the history gate reduces overall NDCG@10 by $7.6\%$--$8.2\%$.

\begin{table*}[!t]
\centering
\caption{Cross-backbone Recall@20 and NDCG@20 on Beauty and Yelp. Baselines retain the stronger published scores from \citet{lee2026ace} (matched \texttt{aug=False} \textsc{ACE} reruns score lower: \textsc{GRU4Rec} 0.0390/0.0169 Beauty, 0.0216/0.0088 Yelp; \textsc{BERT4Rec} yields Recall/NDCG of 0.0747/0.0299 on Beauty and 0.0718/0.0285 on Yelp).}
\label{tab:backbones}
\footnotesize
\renewcommand{\arraystretch}{1.04}
\setlength{\tabcolsep}{0pt}
\begin{tabular*}{\textwidth}{@{\extracolsep{\fill}}l rr c rr c rr c rr@{}}
\toprule
\multirow{3}{*}{\textbf{Model}} & \multicolumn{5}{c}{\textbf{Beauty}} && \multicolumn{5}{c}{\textbf{Yelp}} \\
\cmidrule{2-6}\cmidrule{8-12}
 & \multicolumn{2}{c}{\textbf{GRU4Rec}} && \multicolumn{2}{c}{\textbf{BERT4Rec}} && \multicolumn{2}{c}{\textbf{GRU4Rec}} && \multicolumn{2}{c}{\textbf{BERT4Rec}} \\
\cmidrule{2-3}\cmidrule{5-6}\cmidrule{8-9}\cmidrule{11-12}
 & R@20 & N@20 && R@20 & N@20 && R@20 & N@20 && R@20 & N@20 \\
\midrule
ID only & 0.0537 & 0.0244 && 0.0384 & 0.0157 && 0.0358 & 0.0193 && 0.0355 & 0.0138 \\
\midrule
LLM2X~\cite{harte2023llm2x} & 0.0758 & 0.0318 && 0.0737 & 0.0297 && 0.0454 & 0.0191 && 0.0726 & 0.0293 \\
WhitenRec+~\cite{zhang2024whitenrec} & 0.1022 & 0.0428 && 0.0839 & 0.0335 && 0.0765 & 0.0314 && 0.0713 & 0.0281 \\
LLMEmb~\cite{liu2025llmemb} & 0.0907 & 0.0371 && 0.0857 & 0.0344 && 0.0675 & 0.0282 && 0.0728 & 0.0290 \\
AlphaRec~\cite{sheng2025alpharec} & 0.1025 & 0.0430 && 0.0921 & 0.0369 && 0.0762 & 0.0311 && 0.0756 & 0.0303 \\
AlphaFuse~\cite{hu2025alphafuse} & 0.0992 & 0.0420 && 0.0841 & 0.0333 && 0.0762 & 0.0339 && 0.0811 & 0.0333 \\
ACE~\cite{lee2026ace} & 0.1107 & 0.0466 && 0.0926 & 0.0372 && 0.0860 & 0.0379 && 0.0838 & 0.0346 \\
\midrule
\textbf{\modellight{}} & \underline{0.1571} & \underline{0.0798} && \underline{0.1531} & \underline{0.0765} && \underline{0.1011} & \textbf{0.0438} && \underline{0.1022} & \textbf{0.0468} \\
\textbf{\model{}} & \textbf{0.1685} & \textbf{0.0838} && \textbf{0.1696} & \textbf{0.0839} && \textbf{0.1025} & \underline{0.0425} && \textbf{0.1071} & \underline{0.0460} \\
\bottomrule
\end{tabular*}
\end{table*}

\parhead{Synthetic histories and cross-fitting.}
On Toys, removing synthetic pairs lowers mean NDCG@10 across seeds from $0.0893$ to $0.0867$ and tail NDCG@10 from $0.0753$ to $0.0711$. At the same sampling budget, uniform seed selection yields $0.0744$ on Beauty and $0.0892$ on Toys, close to inverse-square-root weighting. Both strategies expose the student to items that rarely occur in observed histories. On Toys, cross-fitting improves mean NDCG@10 by $0.0005$ and mean Recall@20 by $0.0023$ across three training seeds.

\parhead{History structure and length.}
Using only the final transition to fit the teacher yields $0.0663$ NDCG@10 on Toys. Reconstructing unordered histories yields $0.0781$, and predicting each successive item from its prefix yields $0.0892$. 

\parhead{When does the student improve on the teacher?}
For histories longer than ten items, the student's NDCG@10 exceeds the teacher's on Toys ($0.0820$ versus $0.0706$), Beauty ($0.0911$ versus $0.0794$), and Yelp ($0.0279$ versus $0.0216$). The teacher leads by $0.0019$ on Sports. Masking seen items narrows the student's advantage to $0.0010$ on Beauty and $0.0058$ on Toys. This comparison highlights how the treatment of seen items contributes to the observed differences on long histories.

\parhead{Sensitivity.}
Figure~\ref{fig:analysis} links these results to item frequency. The largest relative gains occur among infrequent targets. On Beauty and Toys, the best observed semantic weight is $c_\eta=0.25$, and scores vary little across fusion weights from $0.12$ to $0.25$.

\begin{figure*}[!t]
    \centering
    \includegraphics[width=\textwidth]{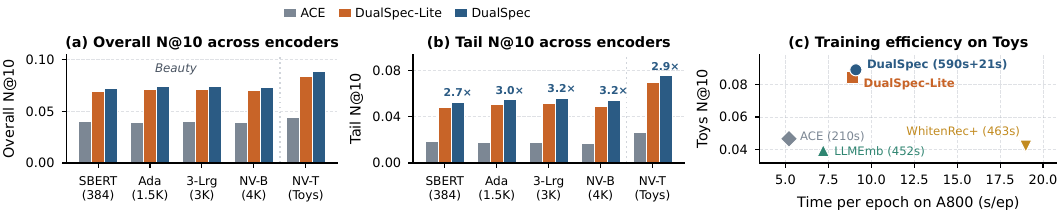}
    \caption{Overall (a) and tail (b) NDCG@10 across encoders with 384 to 4,096 dimensions. Panel (c) compares per-epoch training time on Toys using one A800 GPU. Parentheses indicate total training time.}
    \label{fig:transfer_eff}
\end{figure*}
\subsection{Encoder and Backbone Transfer (RQ4)}

\parhead{Changing the text encoder.}
Holding \textsc{SASRec} fixed and varying encoders from 384 to 4,096 dimensions (Figure~\ref{fig:transfer_eff}(a)--(b)), \model{} achieves Beauty NDCG@10 of $0.0723$ (\textsc{SBERT}), $0.0738$ (\texttt{text-embedding-\allowbreak ada-002}), and $0.0728$ (\texttt{NV-Embed-v2}), outperforming \textsc{ACE} by $79.9\%$--$85.9\%$ overall and $2.74\times$--$3.19\times$ on tail targets. On Toys with \texttt{NV-Embed-v2}, \model{} maintains $0.0887$ overall and raises tail NDCG@10 to $0.0758$.

\parhead{Changing the sequence model.}
Table~\ref{tab:backbones} compares \textsc{GRU4Rec} and \textsc{BERT4Rec} with published baselines~\cite{lee2026ace}. On Beauty, \model{} lifts NDCG@20 to $0.0838$ ($+79.8\%$) and $0.0839$ ($+125.5\%$); on Yelp, both backbones reproduce the \textsc{SASRec} pattern where \modellight{} leads NDCG@20 and \model{} leads Recall@20.

\subsection{Inference Cost and Teacher Scalability (RQ5)}

\begin{table}[!b]
\centering
\caption{Teacher fitting on an 80\,GB A800 (10 PCG iterations). N@10 reports standalone \modelt{} test \textsc{Raw} accuracy (matching Table~\ref{tab:ablation}); Ov.\ is full-catalog top-128 neighbor overlap with Dense; Err.\ is mean absolute top-128 entry error normalized by mean exact entry magnitude. Synthetic runs use 100K items and 1M prefixes.}
\label{tab:scalability}
\footnotesize
\renewcommand{\arraystretch}{1.12}
\setlength{\tabcolsep}{0pt}
\begin{tabular*}{\linewidth}{@{\extracolsep{\fill}}llrrrrr@{}}
\toprule
\textbf{Catalog} & \textbf{Solver} & \textbf{Time} & \textbf{VRAM} & \textbf{N@10} & \textbf{Ov.} & \textbf{Err.} \\
\midrule
\multirow{3}{*}{\shortstack[l]{\textbf{Toys}\\($11.9\text{K}$)}}
 & Dense & 3.4\,s & 5.1\,GB & 0.0818 & 1.000 & 0 \\
 & PCG ($r{=}3072$) & 5.7\,s & 1.8\,GB & 0.0818 & 1.000 & $1{\times}10^{-5}$ \\
 & PCG ($r{=}512$) & 4.4\,s & 1.5\,GB & 0.0808 & 0.947 & $2.3{\times}10^{-2}$ \\
\midrule
\multirow{3}{*}{\shortstack[l]{\textbf{Yelp}\\($20.0\text{K}$)}}
 & Dense & 12.8\,s & 14.1\,GB & 0.0237 & 1.000 & 0 \\
 & PCG ($r{=}3072$) & 16.6\,s & 3.3\,GB & 0.0237 & 1.000 & $2{\times}10^{-5}$ \\
 & PCG ($r{=}512$) & 13.4\,s & 2.9\,GB & 0.0234 & 0.945 & $2.6{\times}10^{-2}$ \\
\midrule
\multirow{2}{*}{\shortstack[l]{\textbf{Synth.}\\($100\text{K}$)}}
 & Dense & -- & $>120$\,GB & -- & -- & -- \\
 & PCG ($r{=}512$) & 198.1\,s & 7.3\,GB & -- & -- & -- \\
\bottomrule
\end{tabular*}
\end{table}

\parhead{Training and inference.}
On one A800 GPU, training the student on Toys takes 9.1 seconds per epoch, compared with 5.2 for \textsc{ACE}, 7.2 for \textsc{LLMEmb}, and 19.0 for \textsc{WhitenRec+} (Figure~\ref{fig:transfer_eff}(c)). Student training takes 590 seconds in total. Fitting the full teacher and five fold-specific teachers adds 21 seconds.

After 50 warm-up batches, we time 300 synchronized runs. For 1,024 users, \textsc{ACE}, \modellight{}, and \model{} take $8.09\pm2.08$, $10.12\pm2.07$, and $11.40\pm2.49$\,ms. Single-user times are 1.85, 2.25, and 2.72\,ms. Reducing $B$ from 128 to 32 cuts storage from 8.7 to 2.2\,MB while retaining $98.8\%$ of Toys NDCG@10 (Figure~\ref{fig:analysis}(c)).

\parhead{Offline fitting.}
With the full semantic features and ten PCG steps, the solver cuts peak memory by $65\%$ on Toys and $77\%$ on Yelp relative to dense inversion (Table~\ref{tab:scalability}). Top-128 neighbor overlap is $1.000$ to three decimal places and relative error is at most $2\times10^{-5}$. The memory saving comes at a cost in fitting time. One solve takes 5.7 seconds on Toys and 16.6 seconds on Yelp, compared with 3.4 and 12.8 seconds for dense inversion. For catalogs that fit in memory, the dense solver is faster on both benchmarks.

\parhead{Effect of approximating the teacher.}
At width 512, neighbor overlap on Toys falls to $0.947$. Teacher NDCG@10 falls from $0.0818$ to $0.0808$, while the combined model changes from $0.0887$ to $0.0883$. A single fit on 100,000 synthetic items and one million prefixes takes 198.1 seconds and 7.3\,GB of GPU memory.

\section{Discussion}
\label{sec:discussion}

\parhead{What does distillation add?}
The student alone outperforms direct fusion of the linear teacher with \textsc{ACE} on Beauty and Toys. Distillation gives the student access to distinctions missing from its initial projection through the probabilities assigned to rare candidates. Observed next items also supply evidence for departures from the additive teacher ranking.

\parhead{Context and repeat consumption.}
The substitution analysis in Section~\ref{sec:lite} identifies a restriction on the teacher's raw scores. The student can learn different effects for the same substitution in different histories. Its advantage on long histories varies by domain and shrinks when we mask seen candidates. On Beauty, for example, the gap falls from $0.0117$ to $0.0010$. The history gate therefore matters when interpreting comparisons between the linear teacher and the neural student.

\parhead{When should the teacher remain online?}
Teacher fusion improves recall across all four datasets. For applications that display the first few results, repeat consumption also matters. On Yelp the student alone ranks repeat targets more accurately and achieves the highest overall NDCG. The two variants also differ in what they require at serving time. Once training ends, the student can rank items without retrieving teacher scores. Keeping the teacher online adds 0.47 ms per request for a single user on Toys and 1.28 ms per batch of 1,024 users. For a service that uses the model to generate candidates, the relevant comparison is the gain in recall at the chosen cutoff against the additional latency at its typical batch size.

\parhead{Scope.}
The 5-core datasets cover rare items with observed interactions. A cold-start split would test items with no prior interactions. A global time cutoff would let us track how ranking accuracy changes as demand shifts after training.

\section{Conclusion}
\label{sec:conclusion}

\model{} learns directed item relations before compression. By distilling rankings, a compact student can use semantic information outside its initial text projection while learning from observed choices. The student retains most of the gains on Amazon. On Yelp, the teacher improves discovery but reduces accuracy on repeat visits. These findings motivate adapting the fusion weight to the likelihood of repeat consumption in each history.

\clearpage\balance
\setlength{\parfillskip}{0pt plus 1fil}
\bibliographystyle{ACM-Reference-Format}
\bibliography{references}

\end{document}